\documentclass[sigconf]{acmart}

\AtBeginDocument{%
  }

\copyrightyear{2027}
\acmYear{2027}
\setcopyright{cc}
\setcctype{by-nc-nd}
\acmConference[KDD '27]{Proceedings of the 33rd ACM SIGKDD Conference on Knowledge Discovery and Data Mining V.1}{August 01--05, 2027}{San Jose, CA, USA}
\acmBooktitle{Proceedings of the 33rd ACM SIGKDD Conference on Knowledge Discovery and Data Mining V.1 (KDD '27), August 01--05, 2027, San Jose, CA, USA}
\acmISBN{979-8-4007-3134-1/2027/08}
\acmDOI{10.1145/3862868.3871604}

\usepackage{amsmath}
\makeatletter
\@ifpackageloaded{newtxmath}{}{\usepackage{amssymb}}
\@ifundefined{KV@Gin@artifact}{\define@key{Gin}{artifact}[true]{}}{}
\makeatother
\usepackage{booktabs}
\usepackage{multirow}
\usepackage{graphicx}
\usepackage{algorithm}
\usepackage{algpseudocode}
\usepackage{tabularx}
\usepackage{xspace}
\usepackage{makecell}
\usepackage{subcaption}
\usepackage{pifont}
\usepackage{booktabs}
\usepackage{xspace}
\newcommand{\model}{EpiFlow\xspace}

\begin{document}

\title{EpiFlow: Preference-Aligned Discrete Flow Matching for Target-Conditioned Epitope Design}

\author{Gufeng Yu}
\authornote{Both authors contributed equally to this research.}
\orcid{0000-0003-0628-8714}
\affiliation{%
  \institution{AGI Institute, School of Computer Science, Shanghai Jiao Tong University}
  \city{Shanghai}
  \country{China}}
\email{jm5820zz@sjtu.edu.cn}

\author{Letian Chen}
\authornotemark[2]
\orcid{0009-0001-0778-0762}
\affiliation{%
  \institution{Shanghai Innovation Institute \\ AGI Institute, School of Computer Science, Shanghai Jiao Tong University}
  \city{Shanghai}
  \country{China}}
\email{clt2001@sjtu.edu.cn}

\author{Zhenran Xiao}
\orcid{0009-0003-6834-4387}
\affiliation{%
  \institution{AGI Institute, School of Computer Science, Shanghai Jiao Tong University}
  \city{Shanghai}
  \country{China}}
\email{xiaozhenran@sjtu.edu.cn}

\author{Junkun Guo}
\orcid{0009-0003-1346-084X}
\affiliation{%
  \institution{AGI Institute, School of Computer Science, Shanghai Jiao Tong University}
  \city{Shanghai}
  \country{China}}
\email{guojunkun@sjtu.edu.cn}

\author{Francesca Grisoni}
\orcid{0000-0001-8552-6615}
\affiliation{%
  \institution{Institute for Complex Molecular Systems, Department of Biomedical Engineering, Eindhoven University of Technology}
  \city{Eindhoven}
  \country{Netherlands}}
\email{f.grisoni@tue.nl}

\author{Yang Yang}
\correspondingauthor
\orcid{0000-0001-5720-773X}
\affiliation{%
  \institution{AGI Institute, School of Computer Science, Shanghai Jiao Tong University}
  \city{Shanghai}
  \country{China}}
\email{yangyang@cs.sjtu.edu.cn}

\renewcommand{\shortauthors}{Gufeng Yu et al.}

\begin{abstract}
AI-driven peptide design has emerged as a prominent frontier for immunotherapy, especially cancer vaccines and T-cell therapies. However, given the intricate binding specificity of the major histocompatibility complex (MHC), current generative approaches struggle to balance precise target conditioning with biophysical validity, thereby limiting their therapeutic utility. To address this, we introduce \model, a framework for target-conditioned epitope design that integrates discrete flow matching based on protein language models (PLMs) with post-training preference alignment. \model employs an adaptive context modulation mechanism to inject MHC information directly into the generative PLM backbone. During post-training, \model aligns the generative model's preference toward stable peptides with strong MHC-binding affinity, thereby harmonizing target-specific binding with biological validity. It achieves a mean binding free energy of -46.14 REU across 100 HLA alleles, demonstrating state-of-the-art structural performance and high interface quality while preserving intrinsic stability. Crucially, the model maintains favorable distributional naturalness and high diversity. By capturing conserved anchor motifs and refining residue interactions, \model offers a solution for \textit{de novo} epitope design in precision immunotherapy.
\end{abstract}



\setlength{\emergencystretch}{1.5em} 
\maketitle
\section{Introduction}
Peptide-based therapeutics represent the forefront of precision medicine, particularly in the realm of immunotherapy. Within this domain, the specific presentation of immunogenic peptides (epitopes) by major histocompatibility complex (MHC) molecules underpins immune responses~\cite{bg1,bg2,neefjes2013peptide}. This interaction is the focal point for developing next-generation immunotherapies~\cite{musunuri2024bringing}, notably cancer neoantigen vaccines, which rely on designing these specific binders for patient-specific MHC alleles~\cite{bg11,bg22,bg33,ott2017immunogenic,marijt2019teipp}. However, given the weak and context-dependent nature of peptide-MHC (pMHC) interactions, generic peptide design lacks therapeutic utility. Consequently, designing epitopes from the vast chemical space that possess biological stability while achieving precise target recognition remains a critical challenge.

\begin{figure}[!t]
    \centering
    \includegraphics[width=\linewidth]{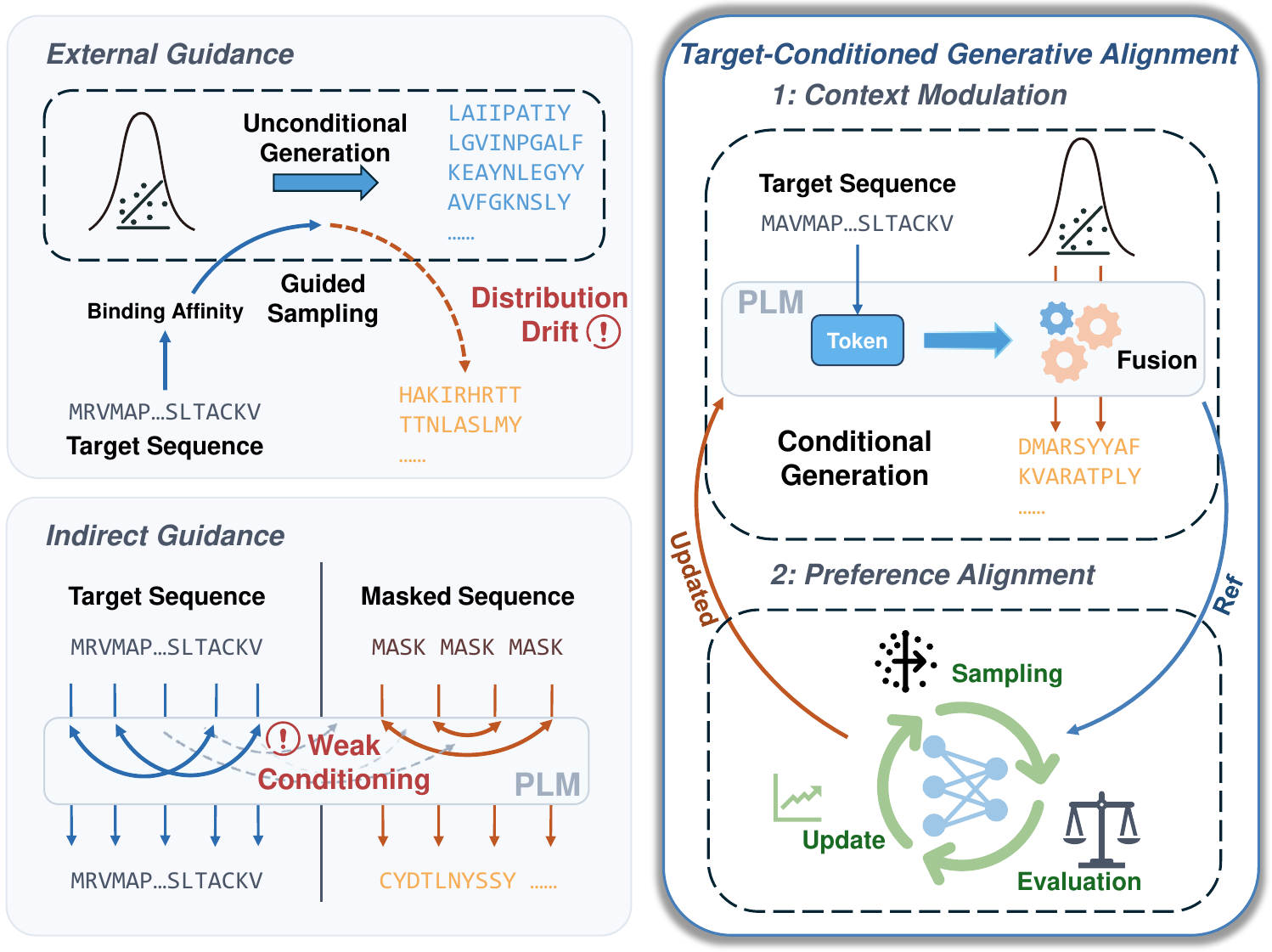}
    \caption{\textbf{Left:} Existing strategies characterized by external guidance or indirect conditioning. \textbf{Right:}  Our framework integrates adaptive context modulation with preference alignment for target-conditioned generation.}
    \label{fig:intro}
    
\end{figure}

To address this, early computational approaches like PepPPO~\cite{pepppo} and RLpMIEC~\cite{rlpmiec} formulate the task as a reinforcement learning (RL) problem where sequences are optimized directly using binding predictors~\cite{lin2024integrating,chu2022transformer,zhu2025hierarchical,li2021deepimmuno}. Expanding to the broader field of peptide generation, recent works mainly adopt two strategies. (1) Two-stage methods, such as PepTune~\cite{peptune} and MOG-DFM~\cite{mogdfm}, pre-train unconditional models and then use external classifier guidance to satisfy functional constraints. (2) PLM-based methods leverage pre-trained protein language models (PLMs) such as the ESM-2~\cite{esm}. For instance, DPLM~\cite{dplm} and PepMLM~\cite{pepmlm} utilize the ESM-2 backbone conditioned on receptor sequences to capture peptide distributions. PepPrCLIP~\cite{pepprclip} integrates contrastive learning to align peptide and target representations.

However, current approaches face a significant dilemma in balancing conditional specificity with biological validity, as illustrated in Figure~\ref{fig:intro}. On one hand, search-based methods prioritize binding reward maximization over biophysical reality, often producing chemically unstable sequences because of reward biases. Similarly, two-stage methods relying on external guidance separate generation from optimization. This heavy reliance on external classifiers leads to manifold deviation, distorting the generative distribution at the expense of intrinsic sequence naturalness. On the other hand, PLM-based methods struggle with indirect conditioning. By treating the target and peptide as a joint sequence, the specific MHC context is often diluted, preventing explicit control. Furthermore, this paradigm risks degrading the pre-trained evolutionary priors, which not only weakens the conditional guidance but also diminishes the model's ability to yield biologically stable candidates in the high-affinity subspace.

To address these challenges, we propose \model, a target-conditioned epitope design method that integrates discrete flow matching (DFM) based on PLMs with biophysical preference alignment.
Unlike approaches relying on indirect conditioning or external guidance, \model treats epitope design as a controllable probability flow. We first employ an adaptive modulation mechanism to inject MHC context directly into the embedding space for precise conditioning, followed by a policy alignment phase that aligns the generative trajectory with biophysical preferences. This approach effectively bridges the gap between evolutionary priors and specific biological functional goals. Our main contributions are:
\begin{itemize}
\setlength{\itemsep}{0pt}
\setlength{\parsep}{0pt}
\item \textbf{Semantics-preserving condition injection:} We propose an adaptive modulation mechanism that dynamically injects ESM-encoded MHC context into the generative backbone. This approach achieves precise conditional control by leveraging unified pre-trained representations, effectively overcoming context dilution.
\item \textbf{Decoupled preference alignment:} We introduce an alignment framework utilizing decoupled reward normalization. This strategy allows the model to simultaneously satisfy requirements for high binding affinity and peptide stability, preventing manifold deviation while preserving distributional naturalness.
\item \textbf{SOTA performance with biophysical validity:} \model achieves state-of-the-art (SOTA) performance in epitope design across several key metrics. Furthermore, \textit{in silico} analysis confirms that our method precisely refines critical residue interactions within the pMHC complex, yielding high-quality candidates suitable for precision immunotherapy.
\end{itemize}

\section{Related Works}

\subsection{Conditioned Discrete Flow Matching}
Discrete flow matching~\cite{descreteflow} adapts continuous flow matching~\cite{lipman2023flow} to categorical data via probability paths on the simplex. While classifier-free guidance~\cite{tong2024improving} typically handles conditional control, integrating external preferences remains an active frontier. Recent techniques, such as Flow-GRPO~\cite{liu2025flowgrpo}, synergize flow-based policies with group relative policy optimization (GRPO) to align the generative trajectory with rewards. This paradigm effectively aligns generative trajectories with non-differentiable rewards, bypassing the computational instability of discrete gradient projection.

\subsection{Protein Language Models}
PLMs have fundamentally transformed sequence representation learning by scaling to billions of parameters on massive evolutionary databases. Encoder-only models (e.g., ESM~\cite{esm1b,esm}, ProtTrans~\cite{prottrans}) provide robust residue-level features, while decoders (e.g., ProGen~\cite{progen}, ProtGPT2~\cite{protgpt2}) and multimodal models (e.g., ESM-3~\cite{esm3}) enable complex sequence generation. However, directly applying these broad representations to hard-constrained tasks like target-specific epitope design necessitates specialized fine-tuning or alignment strategies.

\subsection{Sequence-Based Target-Conditioned Peptide Design}
Peptide design methods can be domain-specific or general-purpose. Domain-specific models like PepPPO~\cite{pepppo} and RLpMIEC~\cite{rlpmiec} use reinforcement learning to maximize MHC-binding rewards. Conversely, general-purpose peptide design approaches follow two primary technical routes. The first route utilizes PLMs (e.g., PepMLM~\cite{pepmlm}, DPLM~\cite{dplm}, PepPrCLIP~\cite{pepprclip}) for masked reconstruction and latent alignment. The second route employs inference-time guidance classifiers (e.g., PepTune~\cite{peptune}, MOG-DFM~\cite{mogdfm}) to steer generative trajectories toward target motifs.

\section{Methods}

\subsection{Problem Formulation}

\textbf{Task Definition.}
Let $\mathcal{A}$ denote the standard amino acid vocabulary. We represent a peptide sequence as $y = (y_1, \dots, y_L) \in \mathcal{A}^*$, where $L$ denotes the variable sequence length and $\mathcal{A}^*$ represents the set of all finite sequences over $\mathcal{A}$. Let $m \in \mathcal{M}$ represent the sequence of a target MHC allele. We characterize the interaction between a peptide $y$ and an MHC $m$ using a binary indicator function $b: \mathcal{A}^* \times \mathcal{M} \rightarrow \{0, 1\}$, where $b(y, m)=1$ indicates that $y$ successfully binds to $m$.

The goal of epitope design is to learn a parameterized conditional generative model $p_\theta(y \mid m)$ that closely approximates the distribution of valid binders. Formally, our objective is to minimize the divergence between the parameterized distribution and the target data distribution conditioned on the binding event:
\begin{equation}
    \min_\theta \mathcal{D} \left( p_{\text{data}}(y \mid m, b(y, m)=1) ~\|~ p_\theta(y \mid m) \right),
    \label{eq:def}
\end{equation}
where $\mathcal{D}$ denotes a probabilistic divergence metric (e.g., Kullback-Leibler (KL) divergence) quantifying the discrepancy between the true posterior of binders and our generative policy.

\subsection{Overview of \model Framework}

\begin{figure*}[!t]
    \centering
    \includegraphics[width=\linewidth]{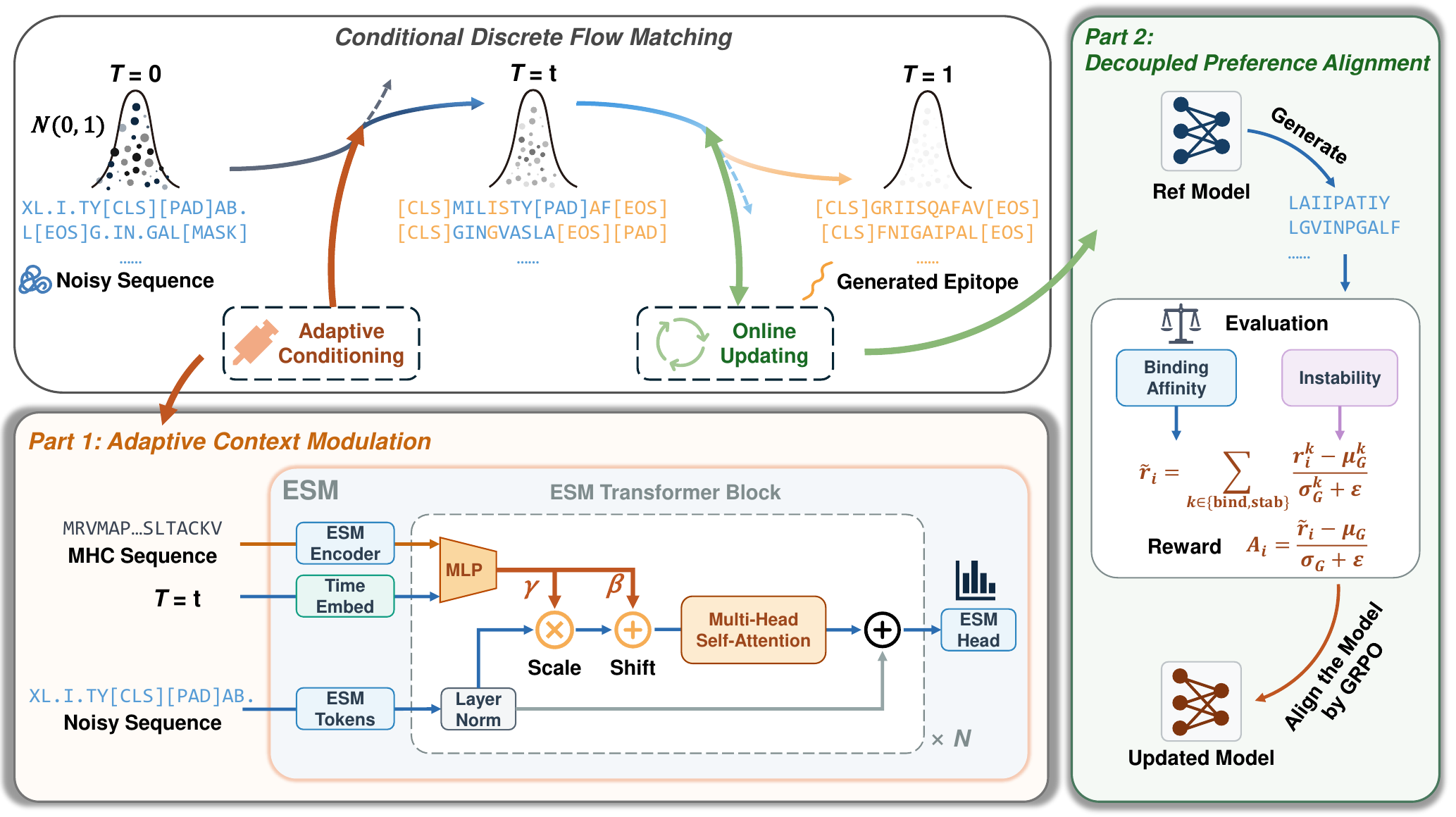}
    \caption{Overview of the \model framework. The framework comprises: (1) \textbf{Adaptive context modulation}, which injects MHC context to establish a target-conditioned probability path; and (2) \textbf{Decoupled preference alignment}, which refines the policy for binding affinity and stability via GRPO while preserving pre-trained priors.}
    \label{fig:method}
\end{figure*}

To solve the formulation in Eq.~\ref{eq:def}, we propose \model, a framework that integrates conditional DFM based on PLMs with biophysical preference alignment. 
As shown in Figure~\ref{fig:method}, we first construct the conditional generative backbone, employing \textbf{adaptive context modulation} to integrate the MHC context directly into the pre-trained ESM-2 embedding space. This mechanism integrates the MHC context directly into the pre-trained ESM-2 embedding space, establishing a conditional probability flow that naturally adheres to the protein grammar. Building upon this foundation, we further enhance the model via \textbf{decoupled preference alignment}. By utilizing group relative policy optimization (GRPO), we refine the flow policy to favor high binding affinity and stability while preserving the learned structural priors. This unified workflow allows \model to generate candidates that are not only statistically likely but also biologically effective.

\subsection{Conditional Discrete Flow Matching}

\subsubsection{Generative Modeling via Probability Paths}

To approximate the conditional distribution of valid binders defined in Eq.~\ref{eq:def}, we employ DFM~\cite{dfm}, which learns a continuous-time probability flow transporting a source distribution (noise) to the target data distribution over $t \in [0, 1]$.

\textbf{Conditional Probability Path.}
We define a time-dependent probability path $p_t(y_t \mid y_1)$ on the probability simplex $\Delta^{|\mathcal{A}|-1}$, interpolating between a source sequence $y_0$ (sampled from a structure-free prior $p_0$) and the target binder sequence $y_1 \in \mathcal{A}^*$ (corresponding to $y$ in Eq.~\ref{eq:def}). The probability of a token $y_t^i$ at index $i$ and time $t$ is given by:
\begin{equation}\label{eq:cpp}
    p_t(y_t^i \mid y_1) = (1 - \kappa_t) p_0(y_t^i) + \kappa_t \delta_{y_1^i}(y_t^i),
\end{equation}
where $\delta$ is the Kronecker delta, and $\kappa_t \in [0, 1]$ is a scalar scheduler increasing monotonically with $\kappa_0=0$ and $\kappa_1=1$. This formulation ensures that as $t \to 1$, the distribution converges to the deterministic target $y_1$.

\textbf{Training Objective.}
The probability path defined in Eq.~\ref{eq:cpp} is governed by a conditional vector field $u_t(y_t \mid y_1)$ that satisfies the continuity equation. 
Although the generative process requires the marginal velocity field, it is challenging to regress it directly in discrete spaces. By leveraging the property that $u_t(y_t \mid y_1)$ points linearly towards the target data, we parameterize the network $p_\theta(y_1 \mid y_t, t, m)$ to predict the clean binder sequence $y_1$ given the noisy state $y_t$ and condition $m$.
Consequently, the training objective simplifies to a cross-entropy loss that maximizes the likelihood of the true binder $y_1$:
\begin{equation}\label{eq:obj}
    \mathcal{L}_{\text{DFM}}(\theta) = -\mathbb{E}_{t, y_1, y_t \sim p_t(\cdot|y_1)} \left[ \sum_{i=1}^{L} \log p_\theta(y_1^i \mid y_t, t, m) \right],
\end{equation}
where $p_\theta(y_1^i \mid y_t, t, m)$ represents the categorical probability assigned by the model to the correct amino acid at position $i$, minimizing this loss effectively aligns the model's implied velocity field with the true conditional vector field.

\textbf{Velocity Reconstruction and Guidance.}
During inference, we generate samples by numerically simulating the probability flow. At each integration step $t$, we first predict the conditional distribution of the target binder $\hat{p}(y_1) = p_\theta(\cdot \mid y_t, t, m)$. The velocity field $v_\theta(y_t, t)$ is then analytically reconstructed based on the difference between the predicted target $\hat{y}_1$ and the current state $y_t$.

To enforce the binding constraint $b(y, m)=1$, we apply classifier-free guidance on the predicted logits before reconstructing the velocity. Let $s_\theta(y_t, t, m)$ denote the pre-softmax logits of the model. The guided logits $\tilde{s}_\theta$ are computed as:
\begin{equation}
    \tilde{s}_\theta(y_t, t, m) = s_\theta(y_t, t, \emptyset) + w \cdot (s_\theta(y_t, t, m) - s_\theta(y_t, t, \emptyset)),
\end{equation}
where $w > 1$ is the guidance scale. We then compute the guided target distribution $\tilde{p}(y_1) = \text{Softmax}(\tilde{s}_\theta)$ and derive the guided velocity field $\tilde{v}_\theta(y_t)$. This effectively steers the generation trajectory towards high-likelihood regions of the binder posterior.

\subsection{Adaptive Context Modulation}
\label{sec:1}

The effectiveness of \model relies on its ability to internalize MHC specificity without disrupting the evolutionary priors of the PLM. We achieve this by injecting context via an adaptive modulation mechanism into an ESM-2 backbone.

\textbf{Peptide Generator.} The denoising network $p_\theta(y_1 \mid y_t, t, m)$ is instantiated using ESM-2 as the backbone, which consists of a stack of bidirectional transformer layers. For a hidden representation $\mathbf{h}^l \in \mathbb{R}^{L \times d}$ at layer $l$, the standard update rule involves self-attention and feed-forward networks with residual connections:

\begin{equation}
\mathbf{h}^{l+1} = \mathbf{h}^l + \text{TransformerLayer}_l\big(\text{LayerNorm}(\mathbf{h}^l)\big).
\end{equation}

Since the training objective described in Eq.~\ref{eq:obj} and the training objective of ESM-2 both involve reconstructing original tokens from a corrupted context, this methodological alignment allows our framework to seamlessly inherit the pre-trained parameters, effectively leveraging ESM-2's evolutionary priors for high-fidelity epitope generation.

\textbf{Global Context Injection.}
To condition the generative flow according to the specific MHC allele and diffusion time step, we map the heterogeneous conditions into a unified global context vector $\mathbf{z}$. The continuous time $t$ is mapped to high-dimensional features via sinusoidal positional embeddings, while the MHC sequence $m$ is processed through a dedicated multi-layer perceptron (MLP) encoder:
\begin{align}
\mathbf{e}_t &= \text{MLP}_{\text{time}}\big([\sin(t\mathbf{f}); \cos(t\mathbf{f})]\big), \\
\mathbf{e}_m &= \text{MLP}_{\text{mhc}}\big(\text{ESM}(m)\big), \\
\mathbf{z} &= \text{MLP}_{\text{fuse}}\big([\mathbf{e}_t; \mathbf{e}_m]\big),
\end{align}
where $\mathbf{f} \in \mathbb{R}^{d/2}$ represents the learnable frequency vector and $[\cdot;\cdot]$ denotes concatenation. The resulting vector $\mathbf{z} \in \mathbb{R}^{d}$ serves as the navigation signal for the flow.

\textbf{Semantics-Preserving Adaptive Modulation.}
Naive concatenation of condition vectors often disrupts the pre-trained feature space of the PLM. To address this, we use an adaptive modulation mechanism. Before entering each transformer block, the hidden states undergo an affine transformation dynamically parameterized by the global context $\mathbf{z}$:
\begin{equation}
\hat{\mathbf{h}}^l = \text{LayerNorm}(\mathbf{h}^l) \odot \big(1 + \gamma_l(\mathbf{z})\big) + \beta_l(\mathbf{z}),
\end{equation}
where $\odot$ denotes element-wise multiplication. The scale $\gamma_l(\mathbf{z})$ and shift $\beta_l(\mathbf{z})$ are projected from $\mathbf{z}$ via a zero-initialized MLP layer.
This zero-initialization strategy is critical: it ensures that at the start of training, $\gamma_l \approx 0$ and $\beta_l \approx 0$, effectively reducing the modulation to an identity mapping. This allows the model to retain ESM-2's full semantic capability initially, while progressively learning to modulate the probability flow towards the MHC-binding manifold.

\subsection{Decoupled Preference Alignment}

While the DFM backbone captures the distributional statistics of natural protein sequences, it does not strictly optimize for specific biophysical properties required for therapeutic applications. To bridge the gap between generative likelihood and functional objectives, we propose a decoupled alignment strategy that transforms the continuous flow process into a stochastic policy amenable to RL.

\subsubsection{Decoupled Advantage Estimation}
We focus on two distinct objectives: binding affinity ($r^{\text{bind}}$) and stability ($r^{\text{stab}}$). To address their scale disparity, we employ a group-based outcome supervision strategy. For a group of generated peptides $\{y_1, \dots, y_G\}$ sampled from the current policy, we compute the raw rewards and then standardize them independently to obtain scale-invariant scores $\tilde{r}_{i, \text{bind}}$ and $\tilde{r}_{i, \text{stab}}$. These are aggregated into a final advantage estimate $A_i$ for each peptide, which serves as the training signal for the policy update.

\textbf{Binding Affinity Predictor.} The binding reward $r^{\text{bind}}\in [0, 1]$ is computed using a predictor $f_\text{bind}(y,m)$ utilizing the ESM-2 as sequence encoder, followed by an MLP head for predicting binding affinity score.

\subsubsection{Trajectory-Based Policy Formulation}

To apply preference optimization on the continuous-time generative model, we formulate the sampling process as a multi-step stochastic decision process. During inference (sampling), we discretize the time horizon $[0, 1]$ into $N$ steps $\{t_0, t_1, \dots, t_N\}$.

\textbf{Stochastic Policy Definition.}
We introduce explicit stochasticity at each solver step by sampling the intermediate target $y_1^{(k)}$ from the predicted distribution. The generative trajectory is thus defined by the sequence of decisions made by the denoising network. We define the log-probability of a generated peptide $y$ under the policy $\pi_\theta$ as the accumulation of log-probabilities of the target predictions along its generation path:
\begin{equation}
    \log \pi_\theta(y \mid m) = \sum_{k=0}^{N-1} \sum_{j=1}^{L} \log p_\theta(y_1^{(k), j} \mid y_{t_k}, t_k, m),
\end{equation}
where $y_1^{(k), j}$ denotes the token sampled at position $j$ during step $k$. This formulation effectively models the ``action" of the agent as the choice of the denoising target at each timestep, allowing us to evaluate the likelihood of the entire generation trajectory.

\subsubsection{Optimization Objective}

We optimize the policy $\pi_\theta$ using a GRPO-style objective that balances reward maximization with trust-region constraints. The training loss consists of a policy gradient term and a regularization term derived from a reference model $\pi_{\text{ref}}$ trained in part 1.

\textbf{Step-Wise KL Regularization.}
To prevent the model's distributional properties from collapsing during RL fine-tuning, we impose a constraint on the intermediate denoising distributions. We calculate the KL divergence between the current policy and the reference model at each time step $t$:
\begin{equation}
    \mathcal{L}_{\text{KL}} = \frac{1}{G} \sum_{i=1}^{G} \frac{1}{N} \sum_{k=0}^{N-1} \mathbb{D}_{\text{KL}}\Big( p_{\text{ref}}(\cdot \mid y_{t_k}^{(i)}, t_k) ~\|~ p_\theta(\cdot \mid y_{t_k}^{(i)}, t_k) \Big).
\end{equation}
This ensures that the local denoising decisions remain anchored to the pre-trained biological manifold.

\textbf{Policy Gradient Loss.}
The policy is updated to maximize the expected advantage of the generated trajectories. Following the implementation in our framework, we utilize the log-difference between the current policy and the reference policy to scale the advantages:
\begin{equation}
    \mathcal{L}_{\text{PG}} = - \frac{1}{G} \sum_{i=1}^{G} \left[ \left( \log \pi_\theta(y_i \mid m) - \log \pi_{\text{ref}}(y_i \mid m) \right) \cdot A_i \right].
\end{equation}
For fixed sampled trajectories and advantages, the frozen reference term contributes no gradient. We perform one policy-gradient update per freshly sampled batch using GRPO-style group-relative advantages and separate KL regularization.

Combining these components, the total objective for this part is:
\begin{equation}
    \mathcal{L}_{\text{total}}(\theta) = \mathcal{L}_{\text{PG}} + \alpha \mathcal{L}_{\text{KL}},
\end{equation}
where $\alpha$ is a coefficient controlling the strength of the regularization. This objective encourages the model to generate high-affinity, stable peptides by adjusting the entire flow trajectory while maintaining the validity of the underlying protein syntax.

\section{Experiments}

\subsection{Experimental Setup}

\subsubsection{Dataset Construction} 
We construct our dataset by curating entries from \cite{mhcflurry2.0} and \cite{marzella2024geometric}. The dataset is curated to strictly include human alleles, removing any entries with inexact binding affinity values. We use a threshold of 500~nM on measured $\mathrm{IC}_{50}$ values to distinguish binders from non-binders. The final dataset comprises 100,178 entries, consisting of 44,102 positive binders and 56,076 negative non-binders. We apply no additional peptide-level deduplication. We reserve ten HLA alleles for zero-shot generation and exclude all their records from predictor training, generator training, and preference alignment under both protocols. We train the conditional generator on positive examples only, which cover 100 distinct MHC alleles and feature peptide lengths ranging from 8 to 15 residues. The affinity predictor uses continuous measurements from both binders and non-binders. For the main experiments, we randomly split the eligible predictor records into training and test sets at a 9:1 ratio. Appendix Section~\ref{app:pre} reports a separate analysis using an allele-clustered predictor split.

\subsubsection{Baselines} 
To comprehensively evaluate \model, we compare it against competitive baselines representing three distinct paradigms. First, PepPPO~\cite{pepppo} and RLpMIEC~\cite{rlpmiec} represent domain-specific approaches that employ RL for pMHC binding optimization. Second, PepTune~\cite{peptune} and MOG-DFM~\cite{mogdfm} exemplify the two-stage strategy, relying on external classifier guidance to refine unconditional outputs. Finally, in the domain of PLM-based generation, we include DPLM~\cite{dplm}, PepMLM~\cite{pepmlm}, and PepPrCLIP~\cite{pepprclip}, which utilize masked reconstruction and contrastive alignment for target conditioning.

\subsubsection{Metrics} 
We evaluate all methods on 100 different MHC molecules, with each method generating 100 peptide candidates per case, resulting in a total of 10,000 peptides generated. 
Some key metrics are used for comparison: 
(1) \textbf{Similarity}, which represents how closely the generated sequences match existing ones, with a lower score indicating higher novelty;
(2) \textbf{Diversity}, which measures the variety of the generated sequences, with a higher score indicating a broader range of unique sequences;
(3) \textbf{Uniqueness}, which denotes the percentage of unique peptides generated, reflecting the model's ability to produce distinct sequences;
(4) \textbf{Instability}~\cite{instability}, which measures the stability of the peptide, where scores below 40 are considered stable and lower values indicate higher stability;
(5) \textbf{plDDT$^p$}, which quantifies the confidence in the predicted local structure for each residue of the generated peptide;
(6) \textbf{ipTM}, which assesses the quality of the predicted interaction interface between the peptide and the MHC, serving as a metric for the structural confidence of the complex formation;
(7) \textbf{dG\_separated ($\Delta$G)}~\cite{interfaceenergy}, which estimates the binding free energy (in Rosetta Energy Units (REU)) of the pMHC complex, with lower values indicating stronger physical binding affinity;
(8) \textbf{Naturalness}, which measures the distributional similarity to natural epitopes using the mean absolute error (MAE) of amino acid frequencies, with lower values indicating higher biological plausibility.

More detailed information about the model implementation, baselines, and metrics can be found in the Appendix Sections~\ref{app:model} and \ref{app:set}.

\subsection{Experimental Results}

\begin{table*}[!h]
    \caption{Performance comparison between \model and baseline methods on the epitope design task. Best in \textbf{bold}, second best \underline{underlined}. \model (w/o RL) and (w/ RL) represent the generative model before and after the biophysical preference alignment phase, respectively. $^{1}$ RLpMIEC is restricted to the 13 most common MHC alleles, as its guidance classifier is trained exclusively on specific data.}
    \centering
    \begin{tabular}{lccccccc}
        \toprule
        Methods  & Similarity (\%)$\downarrow$ & Diversity (\%)$\uparrow$ & Uniqueness (\%)$\uparrow$ & Instability $\downarrow$ & plDDT$^p$ $\uparrow$ & ipTM $\uparrow$ & $\Delta$G $\downarrow$ \\
        \midrule
        PepPPO & 26.09 & 65.38 & \underline{99.91} & 36.91 & 0.8407 & 0.9131 & -28.96      \\
        RLpMIEC$^{1}$ & 27.87 & 69.42 & 99.62 & 41.54 & 0.8617 & 0.9207 & -34.60       \\
        PepTune & 20.60 & 61.74 & 100.00 & \underline{17.38} & 0.7594 & 0.8758 & -17.67     \\
        MOG-DFM & \textbf{19.56} & 67.09 & \textbf{100.00} & \textbf{-56.71} & 0.6001 & 0.7584 & 49.09    \\
        PepMLM & 21.13 & 45.76 & \textbf{100.00} & 42.73 & 0.6095 & 0.7437 & 55.87      \\
        DPLM & \underline{19.98} & 70.35 & 98.49 & 94.92 & 0.8631 & 0.9174 & -28.10     \\
        PepPrCLIP & 25.89 & 69.78 & \textbf{100.00} & 44.31 & 0.8529 & 0.9203 & -29.41    \\
        \midrule
        \model(w/o RL) & 28.26 & \textbf{71.59} & \textbf{100.00} & 38.90 & \underline{0.8696} & \underline{0.9268} & \underline{-44.07} \\
        \model(w/ RL) & 25.81 & \underline{70.47} & \textbf{100.00} & 33.09 & \textbf{0.8761} & \textbf{0.9290} & \textbf{-46.14} \\
        \bottomrule
    \end{tabular}
    
    \label{tab:result}
\end{table*}

\begin{figure*}[!h]
    \centering
    \includegraphics[width=\linewidth]{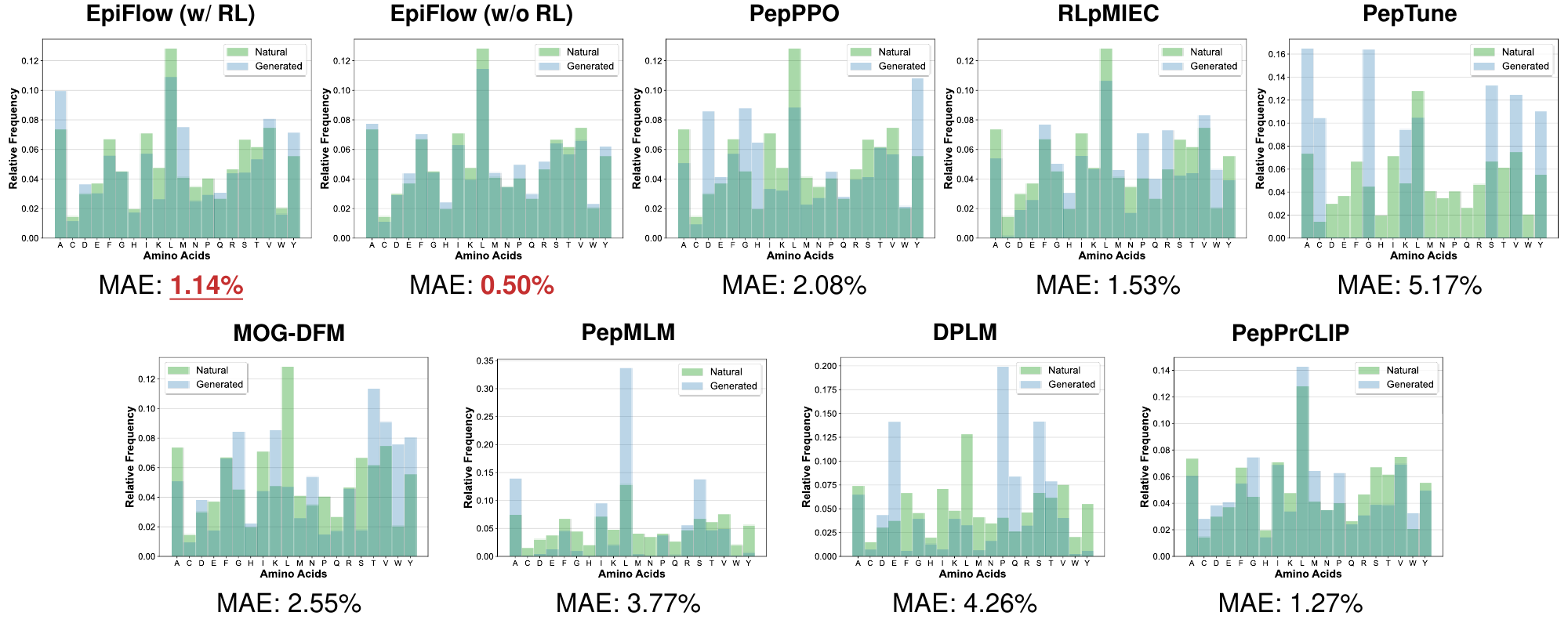}
    \caption{Naturalness of peptides generated from different methods. Best in \textbf{bold}, second best \underline{underlined}.}
    \label{fig:natural}
\end{figure*}

Table~\ref{tab:result} presents a comprehensive comparison, where \model achieves SOTA performance across key metrics. A critical challenge in epitope design is the inherent conflict between \textbf{binding affinity} and \textbf{peptide stability}: high-affinity binders often sacrifice intrinsic stability, while overly stable peptides may lack the necessary flexibility for MHC presentation~\cite{wieczorek2017major,madden1995three}.
Existing methods struggle to balance these competing properties. For instance, MOG-DFM achieves a low instability score (-56.71) but fails to bind ($\Delta$G > 0), suggesting the generation of non-functional sequences. Conversely, RLpMIEC, the strongest baseline for binding affinity, achieves reasonable energy (-34.60 REU) but suffers from high instability (41.54).
In contrast, our fully aligned \model (w/ RL) successfully resolves this dilemma. It attains the strongest binding energy of -46.14 REU, representing a 33\% improvement over RLpMIEC, while simultaneously maintaining a favorable instability score of 33.09.
Furthermore, it also yields the highest interface quality (ipTM: 0.9290) and residue-level confidence (plDDT$^p$: 0.8761), indicating the formation of high-fidelity binding interfaces.

The performance of our unaligned model, \model (w/o RL), highlights the efficacy of the \textbf{adaptive context modulation}. Even without preference alignment, this base model achieves SOTA-level binding energy (-44.07 REU) and interface quality (ipTM: 0.9268, plDDT$^p$: 0.8696), significantly outperforming PLM-based baselines. This result addresses the issue of context dilution often found in PLM-based methods, where the MHC signal is weakened by simple sequence concatenation. In contrast, \model explicitly injects the context into the embedding space to achieve precise conditional control. 
Notably, our framework achieves these results using a lightweight 8M-parameter backbone and surpasses baselines utilizing 650M parameters. This highlights our method's efficiency, where precise conditioning enables superior performance without massive parameter scales.

Finally, the naturalness analysis in Figure~\ref{fig:natural} demonstrates the robustness of our \textbf{decoupled preference alignment}. Manifold deviation remains a common pitfall in peptide design, where optimizing for functional rewards often collapses the natural protein distribution. Approaches relying on external guidance exhibit severe distribution shifts, with PepTune showing a high MAE of 5.17\% and PepPPO exhibiting a divergence of 2.08\%. These results indicate the generation of fewer biologically plausible sequences that exploit reward models. Conversely, \model (w/ RL) maintains an exceptionally low MAE of 1.14\%, which is comparable to the unaligned baseline of 0.50\%. By constraining the policy update with pre-trained flow priors, our strategy effectively improves biophysical properties without distorting the underlying protein grammar. This confirms that \model successfully harmonizes precise conditional generation with biophysical alignment and produces high-quality candidates with high diversity (70.47\%) and perfect uniqueness (100\%).

\subsection{Ablation Study}

We perform an ablation study to systematically evaluate the contributions of evolutionary priors, adaptive semantic conditioning, and the decoupled preference alignment strategy. The results are summarized in Table~\ref{tab:ablation}.

\textbf{Impact of PLM Priors and Adaptive Semantic Conditioning.} We first assess the impact of the generative backbone and the information source used for conditioning. Initializing the model with pre-trained ESM-2 weights improves stability and binding energy compared to random initialization, confirming the necessity of evolutionary priors. Crucially, we investigate the nature of the MHC guidance. When the model relies on one-hot encodings of the MHC allele, it results in suboptimal binding energy as it lacks structural and physicochemical context. In contrast, utilizing ESM-derived embeddings injects rich semantic information into the generation process, drastically improving the binding energy from -35.09 to -44.07 REU. 
This shows that effective conditioning needs a deep semantic understanding of the MHC, rather than simple categorical indexing. 
The adaptive modulation leverages this semantic information to guide the model, and we further validate this mechanism through latent representation analysis.
Specifically, \model’s internal embeddings of the ESM backbone form more distinct, target-specific clusters with a Silhouette score of 0.2406. In contrast, the concatenation-based PepMLM yields a lower score of 0.1292, indicating substantial representational overlap. (See more details in Appendix Section~\ref{app:latent}.)

\textbf{Impact of Decoupled Multi-Reward Alignment.} We further analyze the impact of different reward configurations during the alignment stage. Optimizing solely for binding affinity marginally improves the energy score but degrades peptide stability to 41.51, a level considered biophysically unstable. This indicates that without constraints, the model exploits the predictor to generate high-scoring but chemically unrealistic sequences. Conversely, employing only the instability penalty produces highly stable peptides but causes a catastrophic degradation in binding energy, suggesting a loss of target compatibility. The full framework, which integrates both objectives via decoupled normalization, achieves the optimal outcome. It attains the strongest binding energy among all settings, surpassing even the affinity-only variant, while maintaining a safe instability profile. This suggests that the stability constraint effectively regularizes the generative space, guiding the policy toward high-quality regions of the protein manifold where true high-affinity binders reside. 
Additionally, decoupled alignment reduces competition among conflicting rewards. Unlike naive weighted-sum training that causes a 12\% drop in binding affinity, the decoupled strategy maintains stable affinity reward. Furthermore, it improves stability and reduces batch reward variance by 65\%. This demonstrates that decoupled normalization ensures steady convergence for biophysical goals and prevents policy collapse.

\begin{table}
    \caption{Ablation study on the impact of different components of \model. \textbf{Pre-train} denotes initialization with pre-trained ESM-2 weights. \textbf{Pre-con} indicates the utilization of ESM-2 embeddings as conditional guidance. \textbf{BA} and \textbf{Stab} represent the binding affinity and instability rewards, respectively, employed during the decoupled preference alignment stage. Best in \textbf{bold}, second best \underline{underlined}.}
    \centering
    \begin{tabular}{cccc|cc}
        \toprule
        Pre-train & Pre-con & BA & Stab & Instability $\downarrow$ & $\Delta$G $\downarrow$ \\
        \midrule
         & \ding{51} & & & 42.40 & -32.54  \\
        \ding{51} & & & & 40.37 & -35.09  \\
        \ding{51} & \ding{51} & & & 38.90  & -44.07 \\
        \ding{51} & \ding{51} & \ding{51} & & 41.51 & \underline{-44.43} \\
        \ding{51} & \ding{51} &  & \ding{51} & \textbf{25.61} & -32.24 \\
        \midrule
        \ding{51} & \ding{51} & \ding{51} & \ding{51} & \underline{33.09}  & \textbf{-46.14} \\
        \bottomrule
    \end{tabular}
    \label{tab:ablation}
\end{table}

\subsection{Case Study}

\begin{figure*}[t]
    \centering
    \includegraphics[width=0.99\linewidth]{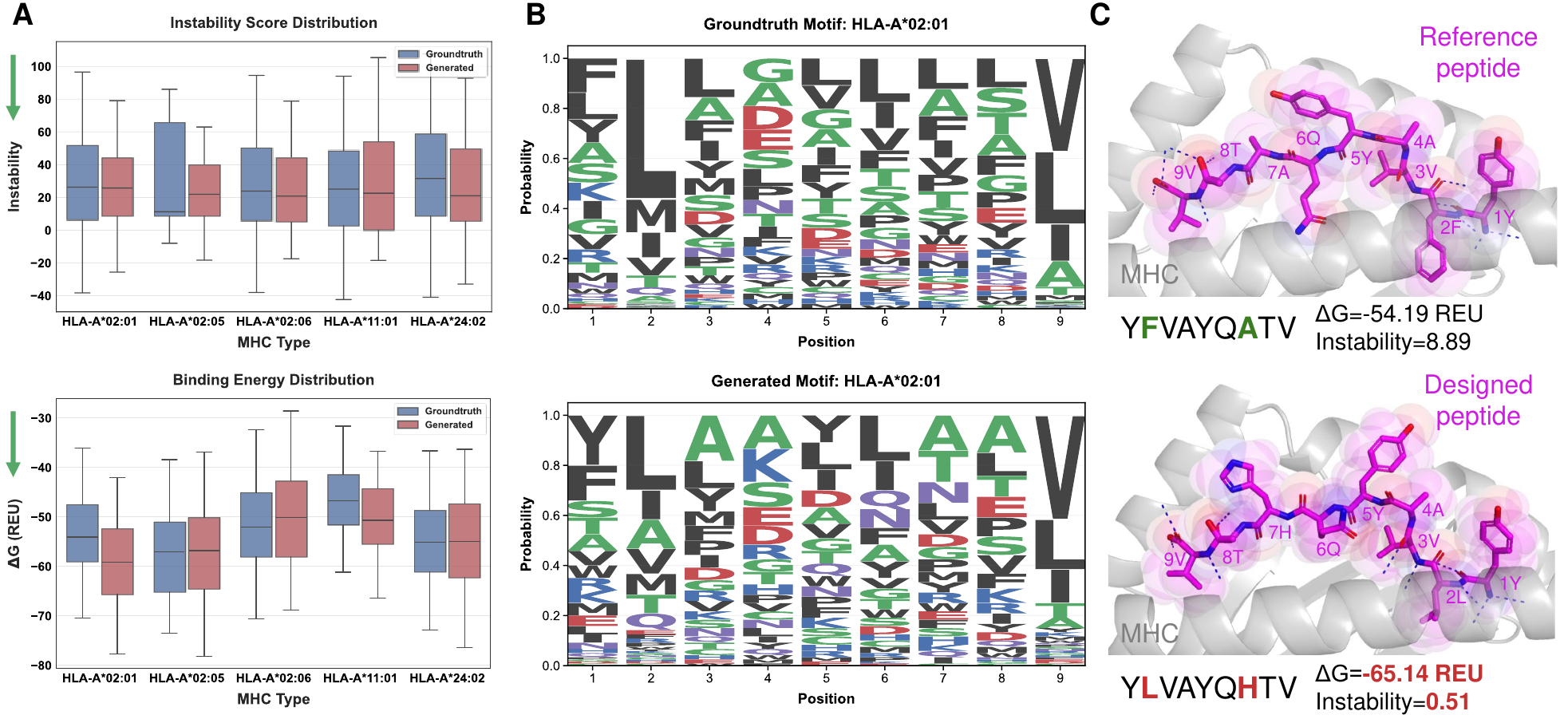}
    \caption{Comprehensive evaluation of generated peptides. \textbf{(A)} Distribution of biophysical properties, including instability scores and binding energies across five MHC alleles (lower values indicate better performance). \textbf{(B)} Comparison of sequence motifs between groundtruth and generated peptides for HLA-A*02:01. \textbf{(C)} \textit{In silico} structural analysis of designed peptides within the pMHC complex.}
    \label{fig:case}
\end{figure*}

\textbf{Biophysical Property Distribution.} To further demonstrate the effectiveness of our method, we analyze pMHC complexes for the five most studied HLA alleles in immunotherapy: HLA-A*02:01, HLA-A*02:06, HLA-A*02:05, HLA-A*11:01, and HLA-A*24:02 (as identified from ClinicalTrials.gov data). As shown in Figure~\ref{fig:case}A, peptides designed by \model exhibit consistent performance across all representative alleles. In terms of binding energy, the designed peptides achieve lower median values compared to ground-truth peptides for HLA-A*02:01 and HLA-A*11:01, while maintaining competitive scores for the remaining alleles. Regarding stability, our generated peptides exhibit instability scores comparable to natural epitopes, ensuring their biological viability. This confirms that our decoupled preference alignment strategy successfully balances the trade-off between binding strength and peptide stability, rather than sacrificing one for the other.

\textbf{Allele-Specific Motif Conservation.} We select HLA-A*02:01 for detailed analysis, as it is the most extensively studied and prevalent allele in human populations~\cite{gonzalez2020allele,sette1999nine}. Biologically, MHC binding is governed by strict structural constraints rather than random interactions, relying on conserved anchor residues at specific positions to stabilize the complex. For HLA-A*02:01, it is well-established that position 2 and the C-terminus serve as the primary anchor sites, with Leucine (L) and Valine (V), respectively, recognized as the optimal residues for high-affinity binding~\cite{falk1991allele}. As visualized in Figure~\ref{fig:case}B, the designed epitope motif aligns closely with these biological ground truths. The model not only correctly identifies Leucine (L) and Valine (V) as the dominant anchors but also successfully captures other biologically permissible residues at these positions (e.g., Methionine (M) at position 2 or Leucine (L) at the C-terminus). This demonstrates that through semantics-preserving adaptive modulation, \model effectively leverages the PLM's knowledge to impose precise, allele-aware constraints that reflect genuine biochemical rules.

\textbf{\textit{In Silico} Structural Plausibility.} Building on the sequence analysis of this representative allele, we finally investigate the structural plausibility via \textit{in silico} structural analysis. Specifically, we predict the pMHC complex structures using AlphaFold 3~\cite{af3} and perform both high- and low-resolution refinement using FlexPepDock~\cite{pepdock}. As shown in Figure~\ref{fig:case}C, the designed candidate significantly outperforms the reference epitope in both binding energy (-65.14 vs. -54.19 REU) and instability (0.51 vs. 8.89). Structural examination reveals two critical optimizations performed by our model. First, at position 2, the substitution to Leucine (L) reinforces the primary anchor, aligning perfectly with the allele-specific motif to enhance the binding affinity of the pMHC complex. Second, at position 7, the model introduces a Histidine (H). The bulky side chain of this residue protrudes upwards from the MHC groove, potentially creating a prominent feature for specific recognition by T-cell receptors. This indicates that \model not only optimizes physicochemical metrics but also generates biologically meaningful epitopes suitable for vaccine candidates in personalized immunotherapy.

\subsection{Few-Shot and Zero-Shot Results}

To demonstrate \model's robustness against data scarcity, we evaluate its performance on both orphan and out-of-distribution (OOD) alleles. First, we test \model on five orphan alleles, each possessing only a single positive binder in the training set. As shown in Table~\ref{tab:orphan}, despite this extreme lack of data, the generated peptides achieve binding energies and stabilities comparable to natural binders. 
\model also demonstrates precise anchor control even for orphan alleles. For instance, the HLA-B*13:02 motif (Figure~\ref{fig:motif}) correctly exhibits a clear dominance of Glutamic acid (E) at Position 2 and hydrophobic residues at Position 9. This pattern is chemically distinct from the Leucine/Methionine (L/M) preference typically observed at Position 2 for HLA-A*02:01, confirming the model's ability to capture distinct allele-specific constraints despite extreme data scarcity.
Furthermore, to assess its zero-shot generalization capability, we conduct experiments on ten OOD alleles where no positive natural binders are available during training. By generating 100 sequences per allele without any further fine-tuning, \model maintains robust performance, achieving an average $\Delta$G of -48.56 REU and a mean instability score of 33.80. This strong generalization capability underscores \model's potential for designing therapeutic epitopes against rare emerging MHC variants in clinical scenarios. (See more detailed results in Appendix Section~\ref{app:zero}.)

\begin{table}
    \caption{Evaluation of \model on five orphan alleles. \textbf{Bold} values indicate better results.}
    \centering
    \begin{tabular}{ccc}
    \toprule
    MHC Name & Gen/Ref Instability $\downarrow$ & Gen/Ref $\Delta$G $\downarrow$\\
    \midrule
       HLA-B*13:02  & 38.69/\textbf{30.54} & -44.52/\textbf{-47.01} \\
       HLA-B*27:01  & \textbf{28.87}/74.88 & -46.12/\textbf{-46.33} \\
       HLA-B*27:06  & \textbf{27.73}/63.47 & -49.06/\textbf{-50.58} \\
       HLA-B*35:08  & \textbf{34.36}/76.54 & -48.48/\textbf{-71.13} \\
       HLA-B*55:01  & 39.16/\textbf{26.78} & \textbf{-51.19}/-45.76 \\
    \midrule
    Mean  & \textbf{33.76}/54.44 & -47.87/\textbf{-52.16} \\
    \bottomrule
    \end{tabular}
    \label{tab:orphan}
\end{table}

\section{Conclusion}

We introduce \model to resolve the conflict between enforcing conditional specificity and preserving the biophysical validity of evolutionary priors. Our approach achieves precise conditional generation via adaptive context modulation and employs decoupled preference alignment to balance binding affinity with peptide stability. Experiments demonstrate that \model attains SOTA performance, yielding candidates with superior structural plausibility and diversity. Ultimately, this work establishes a new paradigm for controllable biological sequence design, offering a powerful tool to accelerate the development of precision immunotherapy.

\section{Limitations and Ethical Considerations}

Despite its strong \textit{in silico} performance, \model's evaluation relies on computational metrics, necessitating wet-lab validation to confirm clinical efficacy. Furthermore, while our framework effectively optimizes MHC-binding affinity, future iterations must integrate broader immunological mechanisms, such as explicit TCR recognition, to fully realize its therapeutic potential.

This work follows established ethical research practices, utilizing only publicly available datasets. We have accurately cited all sources to ensure transparency and proper attribution.

\section{Generative AI Usage}

Generative AI is used for language polishing and proofreading. All research contributions, including ideas, methodology, and results, are the independent work of the authors. No content is directly generated by generative AI.

\begin{acks}
This work was supported by the National Natural Science Foundation of China (Nos. 62272300 and 62672312).
\end{acks}

\section*{Data and Code Availability}

The data and code are available at\newline
\url{https://github.com/GufengYu520/EpiFlow}.

\bibliographystyle{ACM-Reference-Format}
\bibliography{reference}

\appendix

\section{Details of Model}\label{app:model}

\subsection{Model Architecture}

\subsubsection{Generative Backbone} 
Our generator is instantiated using the pre-trained ESM-2 model (\texttt{esm2\_t6\_8M\_UR50D})~\cite{esm}, which employs a stack of transformer blocks to denoise one-hot encoded peptide sequences. The model architecture consists of three key components: (1) a token embedding layer that maps discrete amino acid indices to dense vectors; (2) a stack of six bidirectional transformer blocks that capture residue-level interactions; and (3) a language modeling head that projects the hidden states back to the vocabulary space for token prediction.

The input dimension is aligned with the ESM-2 embedding size of $d=320$. To incorporate time steps, sinusoidal time embeddings are projected and added to the peptide embeddings. The entire denoising network parameterizes the vector field within a conditional discrete flow matching (DFM) trajectory, guiding the evolution from the source distribution to the target epitope distribution.

\subsubsection{Binding Affinity Predictor} 
The binding affinity predictor also uses a pretrained ESM-2 encoder (\texttt{esm2\_t6\_8M\_UR50D}), which produces contextualized token representations for the input sequences. Given a peptide-MHC pair, we process the peptide and MHC sequences to obtain their respective per-residue embeddings. We then apply mean pooling over the valid tokens to derive fixed-length sequence-level embeddings for both the peptide and the MHC. We concatenate the pooled embeddings before feeding them into a three-layer MLP classifier with hidden dimensions 640 and 256, and ReLU activation.

\subsubsection{Stability Reward} 
The stability reward is defined as a step function to penalize peptides exceeding a specific instability threshold:
\begin{equation}
    r^{\text{stab}}(y) = 
    \begin{cases} 
    0, & \text{if } S_{\text{stab}}(y) \le 30 \\
    -1, & \text{if } S_{\text{stab}}(y) > 30 
    \end{cases}
\end{equation}
where $S_{\text{stab}}$ denotes the instability index. We empirically set the threshold to 30 based on the statistical distribution of natural epitopes in our dataset, ensuring that generated peptides meet the rigorous stability standards required for therapeutic applications. This formulation applies a hard penalty exclusively to biophysically unstable candidates.

\subsection{Training Details}

\textbf{Training Configurations.}
We optimize the model using the Adam optimizer. The learning rate is dynamically adjusted via a \texttt{ReduceLROnPlateau} scheduler with a decay factor of 0.5 and a patience of 10 epochs. To ensure training stability, we apply gradient clipping with a maximum norm of 1.0. The generative probability path is governed by a polynomial convex scheduler with power $n=1.0$, interpolating over a continuous time horizon $t \in [0, 1]$. For the preference alignment, we employ GRPO with a KL divergence coefficient of 0.01 to regularize the policy against the frozen reference model. Sequence generation during the rollout phase utilizes the mixture discrete Euler solver, where the advantages are standardized group-wise to reduce variance. All experiments are performed on a single NVIDIA GeForce RTX 3090 GPU.\looseness=-1

\section{Details of Experimental Setups}\label{app:set}

\subsection{Metrics}

We employ a multi-dimensional evaluation protocol comprising sequence-level, structure-level, and function-level metrics to comprehensively assess the quality of the generated epitopes.

For sequence-level evaluation:
\begin{itemize}
\setlength{\itemsep}{0pt}
\setlength{\parsep}{0pt}
\item \textbf{Similarity} score assesses the alignment score between generated peptide sequences and the ground truth sequence within the corresponding pMHC complex. A lower score indicates greater novelty in the generated sequences. This score is calculated using the \texttt{PairwiseAligner} from the Biopython package~\cite{biopython}.

\item \textbf{Diversity} score reflects the dispersion of generated sequences by pairwise alignment scores. A higher score indicates the ability to generate many distinct sequences for a given MHC. This score is also calculated using the \texttt{PairwiseAligner} from the Biopython package.

\item \textbf{Uniqueness} score measures the proportion of unique sequences among the generated peptides. A higher score means more diverse sequences are generated for a given MHC. This score is computed directly by calculating the percentage of unique sequences relative to the total number of generated sequences.

\item \textbf{Naturalness} score quantifies the distributional similarity between generated peptides and natural epitopes. It is calculated as the mean absolute error (MAE) between the amino acid frequencies of the generated set and the validation set of natural binders. Lower values indicate higher biological plausibility and adherence to natural protein grammar.

\end{itemize}

During testing, we use tFold-TCR~\cite{tfoldtcr} to predict the pMHC structures and calculate all the following structure-level metrics. For structure-level evaluation:
\begin{itemize}
\setlength{\itemsep}{0pt}
\setlength{\parsep}{0pt}
\item \textbf{plDDT (Predicted Local Distance Difference Test)} score indicates the model's confidence in the accuracy of the predicted structure for each residue. Higher plDDT scores suggest higher confidence in the predicted structure.

\item \textbf{plDDT$^p$} refers to the plDDT score specifically for the peptide segment in the predicted structure.

\item \textbf{ipTM (Interface Predicted Template Modeling)} score evaluates the quality of the predicted interface between two interacting proteins. It measures how well the predicted interface aligns with known interfaces in the template structures.

\end{itemize}

For function-level evaluation:

\begin{itemize}
\setlength{\itemsep}{0pt}
\setlength{\parsep}{0pt}
    \item \textbf{Instability}~\cite{instability} measures the stability of the peptide, calculated using the \texttt{ProteinAnalysis} from the Biopython package~\cite{biopython}. While a standard score below 40 indicates stability for proteins, for short therapeutic peptides, significantly lower values are preferred to ensure resistance to degradation and intrinsic structural stability before binding.
    
    \item \textbf{dG\_separated ($\Delta$G)} estimates the binding free energy (in Rosetta Energy Units (REU)) of the pMHC complex, with lower values indicating stronger physical binding affinity.  To obtain a robust estimate, we employ a rigorous refinement protocol:
    (1) Initial structures are predicted using \texttt{tFold-TCR}~\cite{tfoldtcr}.
    (2) We perform structural refinement using \texttt{FlexPepDock}~\cite{pepdock}, generating 10 decoys per complex (comprising 5 high-resolution and 5 low-resolution refinement runs).
    (3) The binding energy for each decoy is calculated using the \texttt{InterfaceAnalyzer}~\cite{interfaceenergy} in Rosetta.
    (4) The minimum energy value among the 10 decoys is reported as the final $\Delta$G. Lower values indicate stronger physical binding affinity.

\end{itemize}

Collectively, sequence-level metrics evaluate the model's capacity to generate novel peptides that adhere to natural biological laws. In addition, structure-level and function-level metrics assess the biological plausibility and binding quality of the candidates. Specifically, binding energy and instability scores indicate the therapeutic potential of the generated peptides to form stable and high-affinity pMHC complexes.\looseness=-1

\subsection{Baselines}

To comprehensively evaluate the performance of \model, we compare it against a diverse set of representative baselines spanning three distinct paradigms. The implementation details for each category are as follows:\looseness=-1

\subsubsection{Domain-Specific Methods} 
These methods are specialized frameworks designed specifically for generating MHC-binding peptides. 
\textbf{PepPPO}~\cite{pepppo} formulates the task as a reinforcement learning problem and supports conditioning on arbitrary MHC alleles, allowing us to evaluate it across all 100 MHC alleles in our dataset. 
In contrast, \textbf{RLpMIEC}~\cite{rlpmiec} relies on allele-specific classifiers and is architecturally restricted to a fixed set of common alleles. Consequently, we evaluate RLpMIEC exclusively on the intersection of our dataset and the 13 MHC alleles it supports. For both methods, we utilize their official implementations to generate peptides conditioned on the target MHCs.

\subsubsection{Two-Stage Guidance Methods} 
Both \textbf{PepTune}~\cite{peptune} and \textbf{MOG-DFM}~\cite{mogdfm} represent the two-stage paradigm, enabling multi-objective external guidance. To ensure a fair comparison, we first fine-tune their underlying unconditional generative models using our training peptide corpus to capture the basic distribution. Subsequently, we replace their original guidance classifiers with the same binding affinity and stability predictors employed in our \model framework.

\subsubsection{PLM-Based Methods} 
We include three methods that leverage pre-trained PLMs: \textbf{DPLM}~\cite{dplm}, \textbf{PepMLM}~\cite{pepmlm}, and \textbf{PepPrCLIP}~\cite{pepprclip}. We fine-tune these models on our curated training dataset, adapting them to the specific task of target-conditioned epitope generation.

\balance
\section{Details of Experimental Results}

\subsection{Latent Representation Analysis}\label{app:latent}

We analyze the internal representation space of the ESM backbone to understand how MHC information is processed. This analysis compares the adaptive modulation in \model with the sequence concatenation used in baseline methods to observe the separation of representations under different MHC conditions.\looseness=-1

The experiment is conducted on a diverse set of 100 MHC alleles, with 100 candidate peptides generated for each allele. To isolate the impact of the conditioning mechanism, we extract the deep latent embeddings from the final hidden layer of the fine-tuned backbones for both \model and the concatenation-based baseline, PepMLM. We then evaluate the clustering quality of these embeddings in the representation space using the Silhouette score, which measures the ratio of inter-cluster separation to intra-cluster cohesion. A higher score indicates a stronger ability to distinguish between different MHC targets. Specifically, for a given peptide embedding $i$, the Silhouette coefficient is mathematically defined as:

\begin{equation}
    s(i) = \frac{b(i) - a(i)}{\max(a(i), b(i))}.
\end{equation}

Here, $a(i)$ represents the mean intra-cluster distance, calculated as the average Euclidean distance between $i$ and all other embeddings conditioned on the same MHC allele. Conversely, $b(i)$ denotes the mean nearest-cluster distance, defined as the minimum average distance from $i$ to all embeddings associated with any other single MHC allele. The global Silhouette score is then computed as the average $s(i)$ across all 10,000 generated sequences ($100 \text{ alleles} \times 100 \text{ peptides}$). This explicit geometric formulation rigorously quantifies whether the generative manifold is cleanly partitioned into non-overlapping, allele-specific subspaces.\looseness=-1

\subsection{Few-Shot and Zero-Shot Results}\label{app:zero}

This section provides an extended evaluation of \model under data-scarce scenarios, specifically focusing on orphan alleles (few-shot) and entirely unseen alleles (zero-shot).

\begin{figure}
    \centering
    \includegraphics[width=0.85\linewidth]{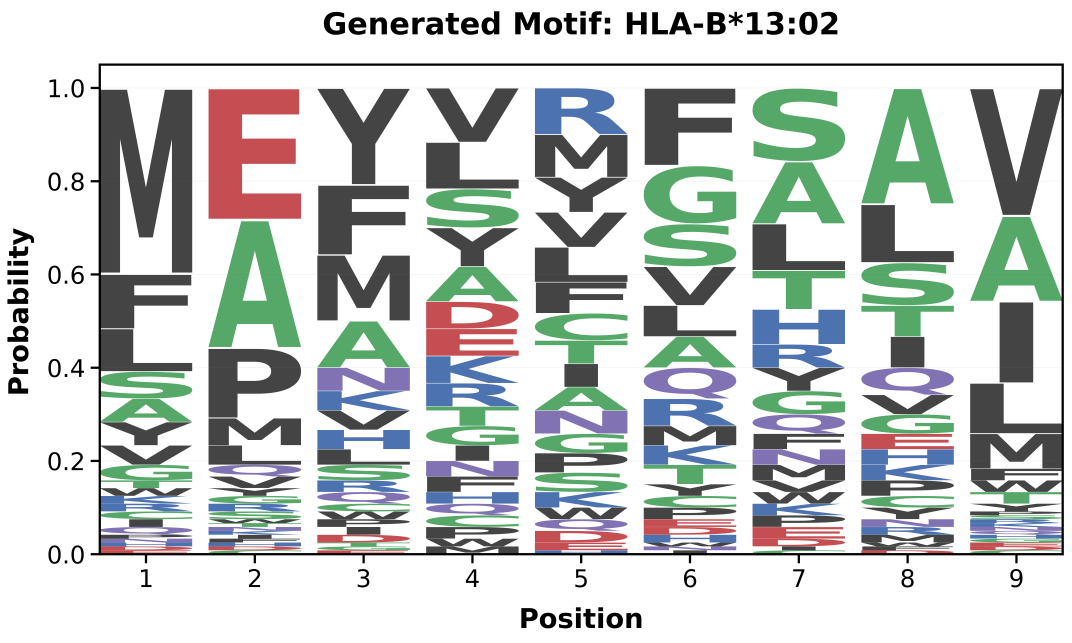}
    \caption{Sequence motif of peptides generated by \model for the orphan allele HLA-B*13:02.}
    \label{fig:motif}
\end{figure}

Regarding the few-shot scenarios, \model demonstrates precise anchor control even for orphan alleles. For instance, the sequence motif generated for HLA-B*13:02 (Figure~\ref{fig:motif}) exhibits a clear dominance of Glutamic acid (Glu, E) at Position 2 and hydrophobic residues at Position 9. This pattern is chemically distinct from the Leucine/Methionine (Leu/Met, L/M) preference typically observed at Position 2 for HLA-A*02:01, confirming that \model effectively captures and applies precise allele-specific constraints despite extreme data scarcity.

Transitioning to zero-shot generalization, Table~\ref{tab:zero} provides the detailed evaluation results for ten out-of-distribution (OOD) alleles that are entirely absent from the training data. For each unseen allele, \model generates 100 candidate sequences without any additional fine-tuning. The quantitative results demonstrate that \model maintains robust generative capabilities on these challenging targets, achieving an average instability score of 33.80 and a mean binding free energy ($\Delta$G) of -48.56 REU. These findings highlight the model's potential to reliably design stable and high-affinity epitopes for rare or newly emerging MHC variants.

\begin{table}
    \centering
    \caption{Detailed zero-shot performance of \model on ten unseen OOD alleles.}
    \small
    \begin{tabular}{ccc}
    \toprule
    MHC Name & Instability $\downarrow$ & $\Delta$G $\downarrow$\\
    \midrule
       HLA-A*02:04  & 28.41 &  -35.80 \\
       HLA-B*15:10  & 28.18 &  -60.86\\
       HLA-B*27:02  & 36.78 &  -54.08\\
       HLA-B*27:03  & 47.53 &  -58.16\\
       HLA-B*27:04  & 35.91 &  -50.03\\
       HLA-B*27:09  & 27.55 &  -53.60\\
       HLA-B*27:10  & 35.08 &  -50.47\\
       HLA-B*39:09  & 26.81 &  -38.30\\
       HLA-C*08:03  & 22.96 &  -43.12\\
       HLA-E*01:01  & 48.79 &  -41.21\\
    \midrule
    Mean  & 33.80 & -48.56 \\
    \bottomrule
    \end{tabular}
    \label{tab:zero}
\end{table}

\subsection{Sensitivity to the Affinity Predictor Split}\label{app:pre}

To assess the generalization of the binding affinity predictor, we additionally adopt the allele-clustering protocol of \cite{marzella2024geometric}. We perform PAM30-based hierarchical clustering of HLA pseudosequences within each applicable HLA gene and hold out the most distant clusters, yielding an approximately 9:1 training/validation-to-test split. The ten OOD alleles are excluded under both protocols.\looseness=-1

Under the random split, the predictor achieves Pearson and Spearman correlations of 0.7615 and 0.7651, respectively. Under the stricter allele-clustered split, the corresponding correlations decrease to 0.6749 and 0.6531.

We further align the original pretrained generator using the retrained predictor. On the 100-allele benchmark, the resulting model achieves $\Delta$G = -45.35 REU, compared with -46.14 REU under the original protocol. These results suggest that \model retains competitive structural performance under the stricter predictor split.\looseness=-1

\end{document}